\documentclass[aps,pra,preprint]{revtex4-2}

\usepackage{xcolor}
\usepackage{amssymb,mathrsfs}
\usepackage{latexsym}
\usepackage{amsmath}
\usepackage{euscript}
\usepackage{graphics}
\usepackage{epigraph}
\usepackage{url}
\usepackage{tikz}
\newenvironment{proof}
{\par\medskip\noindent\textit{Proof.}\ }
{\hfill$\square$\par\medskip}

\def\bm\chi{\mbox{\boldmath$\chi$}}

\let\xker=\ker \def\ker{{\xker\,}}

\newcommand{\SpinH}{\mathcal H}
\newcommand{\SpinR}{\mathcal R}
\newcommand{\SpinQ}{\mathcal Q}
\newcommand{\Number}{\mathcal N}

\newtheorem{theorem}{Theorem}[section]
\newtheorem{proposition}[theorem]{Proposition}
\newtheorem{corollary}[theorem]{Corollary}

\newtheorem{example}[theorem]{Example}
\newtheorem{remark}[theorem]{Remark}

\numberwithin{equation}{section}

\date{\today}


\begin{document}

\title[PST in $PT$-symmetric spin chains]
{Perfect state transfer in $PT$-symmetric spin chains}

\author{Maxim~Derevyagin}
\email{maksym.derevyagin@uconn.edu}
\affiliation{Department of Mathematics,
University of Connecticut, 341 Mansfield Road, U-1009,
Storrs, CT 06269-1009, USA}

\author{Emily Shteynberg}
\affiliation{Department of Mathematics,
New York University, 251 Mercer St, New York, NY 10012, USA}

\author{Adrian deCola}
\affiliation{Abdus Salam Centre for Theoretical Physics,
Department of Physics, Imperial College London,
Blackett Laboratory, London SW7 2AZ, United Kingdom}

\author{Adam M. Deinhardt}
\affiliation{Department of Applied Physics and Applied Mathematics, Fu Foundation School of Engineering and Applied Science, Columbia University, 500 W. 120th Street, New York, NY 10027, USA}

\author{Max Meynig}
\affiliation{University of Sheffield, School of Mathematical and Physical Sciences, Hounsfield Road, Sheffield, S3 7RH, United Kingdom}

\author{Andrew Rittenberg}
\affiliation{Department of Mathematics, Department of Physics, University of Hartford, 200 Bloomfield Avenue, West Hartford, CT 06117, USA}

\begin{abstract} 

We study perfect state transfer (PST) in a class of
$PT$-symmetric XX-type spin chains whose Hamiltonians
in the one-excitation sector are represented by
non-Hermitian tridiagonal matrices. First, we show
that PST requires a real and simple spectrum, and
then we obtain a spectral characterization of PST
in terms of the eigenvalue gaps and the signatures
of the corresponding eigenvectors.
In contrast to the Hermitian case, consecutive spectral
gaps can be both odd and even integer multiples of
$\pi/T$, where $T$ is the transfer time.
Another difference from the Hermitian case is that
spectral data satisfying the characterization cannot
always be realized within the prescribed coupling
configuration. To address this issue, we solve the
corresponding inverse spectral problem by establishing
an existence criterion and providing explicit
reconstruction formulas.
Furthermore, by extending the method of spectral
surgery of Vinet and Zhedanov, we construct explicit
families of non-Hermitian $PT$-symmetric spin chains
with PST.
Finally, we give an example illustrating how the failure
of regularity can lead to a different coupling
configuration with simultaneous transfer between pairs
of sites.
\end{abstract}
\maketitle

\section{Introduction and Motivation}

Recall that the transport of quantum state from one location to another is perfect
if it is realized with probability 1. Occurrences of perfect transmission have been
found in some XX chains with inhomogeneous couplings as well as the characterization \cite{Christandl,Kay10,VinetZhedanov}. 
We propose to study a class of $PT$-symmetric, number-preserving XX-type spin chains with non-Hermitian couplings. We begin with a general Hamiltonian of this type and derive its tridiagonal representation in the one-excitation sector. Different choices of the coefficients lead to classical Hermitian spin chains and to $PT$-symmetric models studied in the physics literature. Our main focus is on the $PT$-symmetric subclass
whose tridiagonal representations are indefinite
Jacobi matrices, that is, matrices selfadjoint
with respect to an indefinite inner product
defined by a diagonal matrix with entries $\pm1$.
It is worth noting here that non-Hermitian quantum chains and related $PT$-symmetric many-body systems have also attracted experimental interest, with realizations based on controlled dissipation and quantum simulations on trapped-ion processors \cite{TakasuEtAl,ZhangCarrasquillaKim}. 

\subsection{An XX-type Hamiltonian and its tridiagonal reduction}

Consider $N+1$ spin-$\frac12$ sites, indexed by $j=0,\ldots,N$, with
spin space
\[
\mathscr H=(\mathbb C^2)^{\otimes(N+1)}.
\]
As usual, write
\[
\sigma_j^\pm=\frac12(\sigma_j^x\pm i\sigma_j^y),
\qquad \nu_j=\sigma_j^+\sigma_j^-.
\]
The operator $\nu_j$ is the projection onto an excitation at site $j$
(and acts as the identity on the other tensor factors).  Let
$u_j,v_j\in\mathbb C$, $0\le j<N$, and $a_j\in\mathbb C$,
$0\le j\le N$.  We consider the nearest-neighbor Hamiltonian
\begin{equation}\label{eq:spin-H}
\SpinH
=\sum_{j=0}^{N-1}\left(
 u_j\sigma_{j+1}^+\sigma_j^-
 +v_j\sigma_j^+\sigma_{j+1}^-
 \right)+\sum_{j=0}^N a_j\nu_j.
\end{equation}
In general $\SpinH$ is not Hermitian and it is Hermitian precisely when
$a_j\in\mathbb R$ and $v_j=\overline{u_j}$ for every bond.

Each hopping term moves an excitation without creating or destroying
one.  Therefore the total excitation number
\[
\Number=\sum_{j=0}^N\nu_j
\]
satisfies $[\Number,\SpinH]=0$.  In particular, the one-excitation
subspace
\[
\mathscr H_1=\operatorname{span}\{|0\rangle,\ldots,|N\rangle\},
\]
where $|j\rangle$ denotes the state with its only excitation at site
$j$, is invariant under $\SpinH$.  The action on this subspace is
\begin{equation}\label{eq:action}
\SpinH|j\rangle
=v_{j-1}|j-1\rangle+a_j|j\rangle+u_j|j+1\rangle,
\end{equation}
with the terms outside the index range omitted.  Thus the matrix of
$\SpinH|_{\mathscr H_1}$, in the indicated basis, is
\begin{equation}\label{eq:generic-H}
H=\begin{pmatrix}
 a_0&v_0&0&\cdots&0\\
 u_0&a_1&v_1&\ddots&\vdots\\
 0&u_1&a_2&\ddots&0\\
 \vdots&\ddots&\ddots&\ddots&v_{N-1}\\
 0&\cdots&0&u_{N-1}&a_N
\end{pmatrix}.
\end{equation}
This is the tridiagonal matrix associated with the single-excitation
dynamics.  
Conversely, every complex tridiagonal matrix occurs as a
one-excitation reduction of a Hamiltonian of the form
\eqref{eq:spin-H}. Throughout, we assume that the off-diagonal entries
of the tridiagonal matrices under consideration
are nonzero.

Let $\SpinR$ reverse the order of the spin sites, and let $K$ denote
complex conjugation in the $\sigma^z$-product basis.  Then
\[
\SpinR\sigma_j^\pm\SpinR^{-1}=\sigma_{N-j}^\pm,
\qquad
\SpinR\nu_j\SpinR^{-1}=\nu_{N-j}.
\]
The condition
\[
(\SpinR K)\SpinH(\SpinR K)^{-1}=\SpinH
\]
is equivalent to
\begin{equation}\label{eq:PT-coeff}
a_{N-j}=\overline{a_j},
\qquad
v_j=\overline{u_{N-1-j}}.
\end{equation}
On $\mathscr H_1$ it becomes
\begin{equation}\label{eq:PT-matrix}
R\overline H R=H,
\qquad Re_j=e_{N-j}.
\end{equation}
Here $T=K$ denotes complex conjugation in the
$\sigma^z$-product basis, as customary for effective
$PT$-symmetric lattice Hamiltonians, rather than
the physical time-reversal operator for
spin-$\frac12$ particles.

\subsection{Real couplings, mirror symmetry, and indefinite
Jacobi matrices}

First, suppose that the parameters in \eqref{eq:spin-H} are
real and the hopping is reciprocal, $u_j=v_j=b_j>0$.
Then the matrix \eqref{eq:generic-H} is a conventional
real Jacobi matrix. If, in addition,
\[
a_{N-j}=a_j,\qquad b_{N-1-j}=b_j,
\]
then $RHR=H$. This is the familiar mirror-symmetric
setting for end-to-end PST in a Hermitian XX chain
\cite{Christandl,Kay10,VinetZhedanov}.

We now retain real on-site coefficients and impose
spatial $PT$ symmetry, while allowing nonreciprocal
hopping. More precisely, let
\begin{equation}\label{eq:real-PT-specialization}
a_j\in\mathbb R,\qquad a_{N-j}=a_j,
\qquad u_j=b_j,\quad v_j=b_{N-1-j},
\qquad b_j\in\mathbb R\setminus\{0\}.
\end{equation}
The reduced matrix then takes the form
\begin{equation}\label{eq:mirror-H}
H=\begin{pmatrix}
 a_0&b_{N-1}&0&\cdots&0\\
 b_0&a_1&b_{N-2}&\ddots&\vdots\\
 0&b_1&a_2&\ddots&0\\
 \vdots&\ddots&\ddots&\ddots&b_0\\
 0&\cdots&0&b_{N-1}&a_N
\end{pmatrix},
\qquad RHR=H.
\end{equation}
Next, following the generalized Jacobi framework of \cite{DerkachDerevyagin}, choose a sequence of signs
$\varepsilon_j\in\{1,-1\}$ and introduce the matrix
\begin{equation}\label{eq:G}
G=\operatorname{diag}(\varepsilon_0,\ldots,\varepsilon_N),
\qquad
\widetilde b_j=\varepsilon_j\varepsilon_{j+1}b_j.
\end{equation}
The matrix $G$ is a Gram matrix and induces the indefinite inner product
\[
[\mathbf x,\mathbf y]_G
=\mathbf y^*G\mathbf x,
\qquad
\mathbf x,\mathbf y\in\mathbb C^{N+1}.
\]
The condition that $H$ be selfadjoint with respect
to the indefinite inner product defined above is
equivalent to $H^*G=GH$, which, in turn, is equivalent to
\begin{equation}\label{eq:constraint}
b_{N-1-j}=\widetilde b_j
=\varepsilon_j\varepsilon_{j+1}b_j,
\qquad 0\le j<N.
\end{equation}
Under this condition, the one-excitation Hamiltonian
takes the form
\begin{equation}\label{eq:indefinite-H}
H=\begin{pmatrix}
 a_0&\widetilde b_0&0&\cdots&0\\
 b_0&a_1&\widetilde b_1&\ddots&\vdots\\
 0&b_1&a_2&\ddots&0\\
 \vdots&\ddots&\ddots&\ddots&\widetilde b_{N-1}\\
 0&\cdots&0&b_{N-1}&a_N
\end{pmatrix},
\qquad
H^*G=GH,\quad RHR=H.
\end{equation}
This matrix is a particular case of the indefinite generalized Jacobi matrices studied \cite{DerkachDerevyagin} (see also \cite{KreinLanger79}).
Its entries are real, and the hopping across the
bond joining sites $j$ and $j+1$ is reciprocal when
$\varepsilon_j\varepsilon_{j+1}=1$, whereas a sign
change produces opposite hopping amplitudes.

\begin{proposition}\label{prop:signs}
Let $\varepsilon_0,\ldots,\varepsilon_N\in\{1,-1\}$.
There exist nonzero real hopping coefficients
$b_0,\ldots,b_{N-1}$ satisfying
\eqref{eq:constraint} if and only if the signature
sequence is palindromic:
\begin{equation}\label{eq:palindromic}
\varepsilon_{N-j}=\varepsilon_j,
\qquad 0\le j\le N,
\end{equation}
or, equivalently, $RGR=G$.
\end{proposition}

\begin{proof}
Suppose that all $b_j$ are nonzero and satisfy
\eqref{eq:constraint}. Applying this condition
to $j$ and $N-1-j$ yields
\[
\varepsilon_j\varepsilon_{j+1}
=\varepsilon_{N-1-j}\varepsilon_{N-j}.
\]
Consequently, the ratio
$\varepsilon_{N-j}/\varepsilon_j$ is independent
of $j$ and equals some $\eta\in\{1,-1\}$.

If $N$ is even, the central site gives $\eta=1$.
If $N$ is odd, the central bond is fixed by
reflection, and its nonzero hopping coefficient
forces the adjacent signatures to agree.
Thus $\eta=1$ in this case as well, proving
\eqref{eq:palindromic}.

Conversely, suppose that the signature sequence
is palindromic. Then
\[
\varepsilon_{N-1-j}\varepsilon_{N-j}
=\varepsilon_j\varepsilon_{j+1},
\]
so the constraints \eqref{eq:constraint} are
compatible under reflection. We may therefore
choose nonzero real hopping coefficients on
one half of the chain and use
\eqref{eq:constraint} to determine those on
the other half. If there is a central bond,
its constraint is automatically satisfied.
\end{proof}

\begin{remark}
The canonical form in \cite{DerkachDerevyagin} uses
positive lower off-diagonal coefficients $b_j>0$.
In our setting, however, this would force $G=\pm I$
by \eqref{eq:constraint}. A diagonal sign similarity
restores positivity while preserving $G$-selfadjointness,
but transforms the ordinary reflection $R$ into a
signed reflection. Thus the framework of
\cite{DerkachDerevyagin} can be readily adapted
to our setting. 
\end{remark}

\subsection{Related non-Hermitian chain models}

Another specialization of the Hamiltonian \eqref{eq:spin-H}
is obtained by taking symmetric real hopping coefficients
and antisymmetric, purely imaginary on-site potentials.
More precisely, let
\begin{equation}\label{eq:zhang-conditions}
u_j=v_j=c_j\in\mathbb R,
\, c_{N-1-j}=c_j,
\, a_j=i\gamma d_j,
\, d_j\in\mathbb R,\quad d_{N-j}=-d_j,
\, \gamma\in\mathbb R.
\end{equation}
The corresponding one-excitation Hamiltonian is
\begin{equation}\label{eq:H-gamma-ZJS}
H_\gamma^{\mathrm{ZJS}}=
\begin{pmatrix}
 i\gamma d_0&c_0&0&\cdots&0\\
 c_0&i\gamma d_1&c_1&\ddots&\vdots\\
 0&c_1&i\gamma d_2&\ddots&0\\
 \vdots&\ddots&\ddots&\ddots&c_{N-1}\\
 0&\cdots&0&c_{N-1}&i\gamma d_N
\end{pmatrix},
\end{equation}
which satisfies
\[
R\overline{H_\gamma^{\mathrm{ZJS}}}R
=H_\gamma^{\mathrm{ZJS}}.
\]
In particular, Zhang, Jin, and Song \cite{ZhangJinSong}
consider the Krawtchouk-type coefficients
\begin{equation}\label{eq:zhang-specific}
c_j=\frac12\sqrt{(j+1)(N-j)},
\qquad 0\le j<N,
\qquad
d_j=\frac N2-j,\qquad 0\le j\le N,
\end{equation}
and investigate conditional perfect state transfer in
the unbroken $PT$-symmetric regime.
Although $H_\gamma^{\mathrm{ZJS}}$ is complex symmetric,
it is not selfadjoint with respect to any diagonal
signature matrix when some $\gamma d_j\ne0$, since
its diagonal entries are not real.

A closely related family of real tridiagonal
Hamiltonians was studied by Znojil
\cite{ZnojilActa,ZnojilMaximal}. To see the connection,
introduce
\[
D=\operatorname{diag}
\bigl(1,-i,(-i)^2,\ldots,(-i)^N\bigr)
\]
and define
\[
H_\gamma^{\mathrm Z}
=D^{-1}(iH_\gamma^{\mathrm{ZJS}})D.
\]
A direct calculation gives
\begin{equation}\label{eq:H-gamma-Z}
H_\gamma^{\mathrm Z}=
\begin{pmatrix}
 -\gamma d_0&c_0&0&\cdots&0\\
 -c_0&-\gamma d_1&c_1&\ddots&\vdots\\
 0&-c_1&-\gamma d_2&\ddots&0\\
 \vdots&\ddots&\ddots&\ddots&c_{N-1}\\
 0&\cdots&0&-c_{N-1}&-\gamma d_N
\end{pmatrix}.
\end{equation}

Unlike $H_\gamma^{\mathrm{ZJS}}$, this matrix is an
indefinite Jacobi matrix. Indeed, with the alternating
signature
\[
G_{\rm alt}
=\operatorname{diag}(1,-1,1,-1,\ldots),
\]
we have
\begin{equation}\label{eq:Z-properties}
(H_\gamma^{\mathrm Z})^*G_{\rm alt}
=G_{\rm alt}H_\gamma^{\mathrm Z},
\qquad
RH_\gamma^{\mathrm Z}R=-H_\gamma^{\mathrm Z}.
\end{equation}
Thus $H_\gamma^{\mathrm Z}$ belongs to the class of
indefinite Jacobi matrices considered in
\cite{DerkachDerevyagin}. The second identity expresses
anti-mirror symmetry, in contrast to the mirror symmetry
of \eqref{eq:indefinite-H}.
In particular, taking
\[
d_j=\frac N2-j,\qquad \gamma=2,
\qquad c_j=g_j,\quad g_{N-1-j}=g_j,
\]
we obtain
\begin{equation}\label{eq:Znojil-explicit}
H^{\mathrm Z}=
\begin{pmatrix}
 -N&g_0&0&\cdots&0\\
 -g_0&2-N&g_1&\ddots&\vdots\\
 0&-g_1&4-N&\ddots&0\\
 \vdots&\ddots&\ddots&\ddots&g_{N-1}\\
 0&\cdots&0&-g_{N-1}&N
\end{pmatrix},
\end{equation}
which is the family of chain Hamiltonians studied
by Znojil \cite{ZnojilActa}. In that work,
selfadjointness with respect to the alternating
indefinite metric is an essential feature of the
construction.

The two families are therefore closely related,
although their respective choices of hopping
coefficients are different. In particular, the
Krawtchouk coefficients \eqref{eq:zhang-specific}
give only one specialization of the more general
symmetric-coupling ansatz appearing in Znojil's
models. The relation between the two Hamiltonians
involves both a diagonal similarity and multiplication
by $i$. The latter rotates the spectrum and cannot
be absorbed into a change of basis.

Finally, we note that other non-Hermitian spin-chain
and lattice models, including XX chains with complex
boundary fields, $PT$-symmetric chains with
position-dependent hopping, and spin chains with
inhomogeneous couplings, have also been studied
in \cite{JoglekarSaxena,Korff,Bytsko}.

\subsection{Evolution and a signed quasiprobability interpretation}

For the real $G$-selfadjoint mirror-symmetric family
\eqref{eq:indefinite-H}, the metric has a natural lift to
the full spin space. Define
\begin{equation}\label{eq:Q}
\SpinQ=\prod_{j=0}^N
\bigl((I-\nu_j)+\varepsilon_j\nu_j\bigr).
\end{equation}
Then $\SpinQ^*=\SpinQ$, $\SpinQ^2=I$,
$\SpinQ|j\rangle=\varepsilon_j|j\rangle$, and the
hopping condition \eqref{eq:constraint} implies
\begin{equation}\label{eq:full-G}
\SpinH^*\SpinQ=\SpinQ\SpinH,
\qquad
\SpinQ|_{\mathscr H_1}=G.
\end{equation}

Let $\Psi(0)$ be an initial state of the spin system,
and let $\psi(0)\in\mathbb C^{N+1}$ represent its
orthogonal projection onto the one-excitation subspace
$\mathscr H_1$, expressed in the basis
$\{|0\rangle,\ldots,|N\rangle\}$.
Since this subspace is invariant under $\SpinH$,
the evolution of $\psi(t)$ is governed by
the Schr\"odinger equation
\[
i\dot\psi(t)=H\psi(t),
\]
whose solution is
\[
\psi(t)=e^{-itH}\psi(0).
\]
Since the evolution operator $U(t)=e^{-itH}$ satisfies
\begin{equation}\label{eq:Gunitarity}
U(t)^*GU(t)=G,
\end{equation}
we obtain
\[
\psi(t)^*G\psi(t)=\psi(0)^*G\psi(0).
\]
Consequently, the signed site weights
\begin{equation}\label{eq:weights}
q_j(t)=\varepsilon_j|\psi_j(t)|^2
\end{equation}
satisfy
\[
\sum_{j=0}^N q_j(t)
=[\psi(0),\psi(0)]_G
=\|\psi(0)\|_G^2
=\psi(0)^*G\psi(0).
\]
If the initial $G$-norm is one, these weights define
a normalized signed distribution, whose entries may
take negative values. Thus the evolution preserves
the total signed weight, suggesting a quasiprobability
interpretation of the dynamics.

Quasiprobability distributions have a long history
in quantum mechanics, particularly in phase-space
formulations and, more recently, in quantum
information theory (see, for example,
\cite{HilleryEtAl,ArvidssonShukurEtAl}).
The present interpretation is, however, primarily
mathematical. The signed weights defined above
are not, in general, Kirkwood--Dirac or Wigner
quasiprobability distributions. Also, conservation of indefinite inner products is 
familiar in $PT$-symmetric quantum mechanics
(see, for example, \cite{Bender07}).
Such conserved quantities need not be positive.

\subsection{Perfect State Transfer}

Bose's proposal to use spin chains for quantum communication
\cite{Bose} stimulated considerable interest in quantum state
transfer. In particular, Christandl et al. \cite{Christandl}
showed that suitably engineered spin networks can achieve
Perfect State Transfer (PST), that is, the transfer of a
quantum state from one site to another with unit fidelity.
The problem has since attracted substantial attention,
including investigations based on graph theory and
spectral methods (see, for example,
\cite{DerevyaginDunneMograbyTeplyaev,CoutinhoGodsil,GodsilZhan}).

For a Hermitian 1D chain, PST from the first to the last site
means that there exist $T>0$ and $\phi\in\mathbb R$ such that
\[
e^{-iTH}\mathbf e_0=e^{i\phi}\mathbf e_N.
\]
Here and throughout, $\mathbf e_0,\ldots,\mathbf e_N$
denote the standard basis vectors of $\mathbb C^{N+1}$.

Zhang, Jin, and Song \cite{ZhangJinSong} observed
that the combined parity and time-reversal operation
can lead to perfect state transfer in certain
$PT$-symmetric networks. Their construction,
however, is conditional, as it applies only to
a restricted class of initial states and, in
general, does not yield perfect transfer between
two localized endpoint states. Motivated by this observation, we investigate
$PT$-symmetric Hamiltonians for which perfect
state transfer between the endpoints is possible.
More precisely, we require
\begin{equation}\label{eq:PST}
e^{-iTH}\mathbf{e}_0=e^{i\phi}\mathbf{e}_N.
\end{equation}

This naturally raises the question of whether perfect state
transfer can occur for genuinely non-Hermitian
$PT$-symmetric Hamiltonians. We begin by showing that
the two-site case is excluded by the symmetry conditions.

\begin{proposition}
Let $H$ be a real $2\times2$ matrix satisfying
\[
RHR=H,\qquad H^*G=GH,
\]
where $G=\operatorname{diag}(\varepsilon_0,\varepsilon_1)$
and $\varepsilon_j\in\{1,-1\}$.
Then $G=\pm I$. In particular, there are no such
matrices with an indefinite signature.
\end{proposition}

\begin{proof}
Since $H$ is mirror symmetric, it has the form
\[
H=\begin{pmatrix}a&b\\b&a\end{pmatrix},
\qquad b\ne0.
\]
The condition $H^*G=GH$ then implies
$\varepsilon_0=\varepsilon_1$, and hence $G=\pm I$.
\end{proof}

However, PST is already possible
for a three-site chain with an indefinite metric.

\begin{example}
Consider
\[
H=
\begin{pmatrix}
3&\sqrt{3/2}&0\\
-\sqrt{3/2}&-1&-\sqrt{3/2}\\
0&\sqrt{3/2}&3
\end{pmatrix},
\qquad
G=\operatorname{diag}(1,-1,1).
\]
A direct calculation shows that
\[
H^*G=GH,\qquad RHR=H.
\]
Moreover, its $\sigma(H)$ can be easily found and it is
\[
\sigma(H)=\{0,2,3\}.
\]
It is not so hard to observe that the vector $\mathbf e_0-\mathbf e_2$ is an eigenvector of $H$
with eigenvalue $3$ and is antisymmetric under
reflection. The remaining two eigenvalues, $0$
and $2$, correspond to the symmetric subspace.
Consequently, at $T=\pi$, the operator
$e^{-i\pi H}$ acts as the identity on the
symmetric subspace and as minus the identity
on the antisymmetric subspace. Thus
\[
e^{-i\pi H}=R,
\]
and, in particular,
\[
e^{-i\pi H}\mathbf e_0=\mathbf e_2.
\]
Hence the corresponding $PT$-symmetric Hamiltonian
exhibits perfect state transfer.
\end{example}

It is worth noting that the consecutive spectral gaps
in this example are $2$ and $1$. In contrast, for a
Hermitian mirror-symmetric Jacobi matrix admitting
perfect state transfer at time $T$, all consecutive
spectral gaps must be odd integer multiples of
$\pi/T$ (see, for example, \cite{Kay10, VinetZhedanov}).
Thus this example shows that the spectral characterization
of PST for $PT$-symmetric Hamiltonians may differ
substantially from its classical Hermitian counterpart.

Unlike Hermitian Hamiltonians, $PT$-symmetric
Hamiltonians need not have real or simple spectra.
Before proceeding to the general case, we show
that PST imposes both conditions on the Hamiltonians
considered here.

\begin{proposition}\label{prop:reflection-PST}
Let $H$ be a tridiagonal
$(N+1)\times(N+1)$ matrix satisfying $RHR=H$.
Then \eqref{eq:PST} holds if and only if
\begin{equation}\label{eq:global-reflection}
e^{-iTH}=e^{i\phi}R.
\end{equation}
Moreover, PST implies that
$H$ has a real and simple spectrum. In particular,
$H$ is diagonalizable.
\end{proposition}

\begin{proof}
The vector $\mathbf e_0$ is cyclic for any irreducible
tridiagonal matrix. Since both $e^{-iTH}$ and
$R$ commute with $H$, so does
\[
A=e^{-iTH}-e^{i\phi}R.
\]
If \eqref{eq:PST} holds, then $A\mathbf e_0=0$.
Consequently,
\[
AH^k\mathbf e_0=H^kA\mathbf e_0=0
\]
for every $k\ge0$. By cyclicity, $A=0$, which
proves \eqref{eq:global-reflection}.
The converse is immediate.

Since $R^2=I$, equation
\eqref{eq:global-reflection} implies that
$e^{-iTH}$ is diagonalizable and has all its
eigenvalues on the unit circle.

A nontrivial Jordan block of $H$ would give rise
to a nontrivial Jordan block of $e^{-iTH}$.
Thus $H$ must be diagonalizable. Since $e_0$
is cyclic for $H$, all its eigenvalues are simple.

Finally, if $\lambda$ is an eigenvalue of $H$,
then $e^{-iT\lambda}$ is an eigenvalue of
$e^{-iTH}$. Therefore
\[
|e^{-iT\lambda}|=1,
\]
which implies $\operatorname{Im}\lambda=0$.
Hence the spectrum of $H$ is real and simple.
\end{proof}

This leads to the problem of characterizing the
spectral data and signature patterns of $PT$-symmetric
Hamiltonians that exhibit perfect state transfer.
In our setting, this reduces to the spectral analysis
of the corresponding indefinite Jacobi matrices.

\section{Spectral characterization of PST}
\label{sec:spectral-characterization}

In this section, we extend the spectral characterization
of perfect state transfer for Hermitian Jacobi matrices
\cite{Kay10,VinetZhedanov} to the $PT$-symmetric setting. 
We begin with the three-site case, which already
illustrates an essential difference from the classical theory. We then
recall the relevant indefinite orthogonality relations before stating
the general characterization.

\subsection{The three-site case}

Consider a real tridiagonal matrix $H$ satisfying
\[
RHR=H,\qquad H^*G=GH,
\]
where $G$ is a diagonal signature matrix. As observed earlier, the
signature is palindromic. In the genuinely indefinite three-site case,
we may therefore assume, without loss of generality, that
\[
G=\operatorname{diag}(1,-1,1).
\]
Mirror symmetry and $G$-selfadjointness then imply that
\begin{equation}\label{eq:three-site-H}
H=\begin{pmatrix}
a&b&0\\
-b&c&-b\\
0&b&a
\end{pmatrix},
\qquad a,c\in\mathbb R,\quad b\in\mathbb R\setminus\{0\}.
\end{equation}

\begin{proposition}\label{prop:three-site-PST}
Let $H$ be given by \eqref{eq:three-site-H}. Then exact endpoint
transfer
\[
e^{-iTH}\mathbf e_0=e^{i\phi}\mathbf e_2
\]
occurs at time $T>0$ if and only if $H$ has three distinct real
eigenvalues $\lambda_1<\lambda_2<\lambda_3$ and one of the following
conditions holds:
\begin{enumerate}
\item If $a=\lambda_1$, then
\[
\lambda_2-\lambda_1=(2m+1)\frac{\pi}{T},
\qquad
\lambda_3-\lambda_2=2k\frac{\pi}{T}.
\]
\item If $a=\lambda_3$, then
\[
\lambda_2-\lambda_1=2k\frac{\pi}{T},
\qquad
\lambda_3-\lambda_2=(2m+1)\frac{\pi}{T}.
\]
\end{enumerate}
Here $m\geq0$ and $k\geq1$ are integers.
\end{proposition}

\begin{proof}
First, observe that
\[
H(\mathbf e_0-\mathbf e_2)=a(\mathbf e_0-\mathbf e_2).
\]
Thus $a$ is an eigenvalue of $H$. Moreover,
\[
\det(\lambda I-H)
=(\lambda-a)\bigl((\lambda-a)(\lambda-c)+2b^2\bigr).
\]
Denote the remaining two eigenvalues by $\lambda_-$ and $\lambda_+$.
If they are real and distinct, with $\lambda_-<\lambda_+$, then
Vieta's formulas give
\[
\lambda_-+\lambda_+=a+c,
\qquad
(a-\lambda_-)(a-\lambda_+)=2b^2>0.
\]
Consequently, $a<\lambda_-$ or $a>\lambda_+$; in particular, $a$ is
either the smallest or the largest eigenvalue of $H$.

Suppose now that exact endpoint transfer occurs at time $T$. By
Proposition~\ref{prop:reflection-PST}, the spectrum of $H$ is real
and simple, and
\begin{equation}\label{eq:three-site-reflection}
e^{-iTH}=e^{i\phi}R.
\end{equation}
Let $\mathbf f=(x,y,z)^T$ be an eigenvector corresponding to an
eigenvalue $\lambda\neq a$. The first and third equations in
$H\mathbf f=\lambda\mathbf f$ yield
\[
(a-\lambda)x+by=0,
\qquad
by+(a-\lambda)z=0.
\]
Hence $x=z$, and therefore $R\mathbf f=\mathbf f$. On the other hand,
\[
R(\mathbf e_0-\mathbf e_2)=-(\mathbf e_0-\mathbf e_2).
\]
Applying \eqref{eq:three-site-reflection} to these eigenvectors, we
obtain
\[
e^{-iT\lambda_-}=e^{-iT\lambda_+}=e^{i\phi},
\qquad
e^{-iTa}=-e^{i\phi}.
\]
Thus $\lambda_+-\lambda_-$ is an even positive integer multiple of
$\pi/T$, while the positive difference between $a$ and either of the
other eigenvalues is an odd integer multiple of $\pi/T$. The two
possible positions of $a$ give the stated conditions.

Conversely, suppose the spectrum is real and simple and one of the
stated sets of conditions holds. Let $\mathbf f_-$ and $\mathbf f_+$
be eigenvectors corresponding to $\lambda_-$ and $\lambda_+$,
respectively, and put
\[
\mathbf f_a=\mathbf e_0-\mathbf e_2.
\]
These eigenvectors form a basis, so
\[
\mathbf e_0=c_-\mathbf f_-+c_+\mathbf f_++c_a\mathbf f_a.
\]
The first and third components of both $\mathbf f_-$ and
$\mathbf f_+$ coincide. Comparing the first and third components
in the last identity gives $c_a=1/2$. Hence
\[
\mathbf e_0=c_-\mathbf f_-+c_+\mathbf f_++\tfrac12\mathbf f_a.
\]
By the assumed spacing conditions, there is a $\phi\in\mathbb R$
such that
\[
e^{-iT\lambda_-}=e^{-iT\lambda_+}=e^{i\phi},
\qquad
e^{-iTa}=-e^{i\phi}.
\]
Consequently,
\begin{align*}
e^{-i\phi}e^{-iTH}\mathbf e_0
&=c_-\mathbf f_-+c_+\mathbf f_+-\tfrac12\mathbf f_a\\
&=\mathbf e_0-\mathbf f_a
=\mathbf e_2.
\end{align*}
This proves PST.
\end{proof}

The proposition also gives an explicit construction from prescribed
spectral data.

\begin{corollary}\label{cor:three-site-inverse}
Let $\lambda_1<\lambda_2<\lambda_3$ be real numbers, and let $T>0$.
Suppose that one consecutive spectral gap is an odd integer multiple
of $\pi/T$ and the other is an even integer multiple of $\pi/T$.
Then there exists a real mirror-symmetric, $G$-selfadjoint matrix of
the form \eqref{eq:three-site-H} with spectrum
$\{\lambda_1,\lambda_2,\lambda_3\}$ that realizes exact endpoint
transfer at time $T$.

Namely, if $\lambda_2-\lambda_1$ is odd and $\lambda_3-\lambda_2$ is even
multiple of $\pi/T$, one can define the entries of the matrix $H$ as follows
\[
a=\lambda_1,\qquad
c=\lambda_2+\lambda_3-\lambda_1,
\qquad
b^2=\frac{(\lambda_2-\lambda_1)(\lambda_3-\lambda_1)}{2}.
\]
If $\lambda_2-\lambda_1$ is even and $\lambda_3-\lambda_2$ is odd multiple
of $\pi/T$,
one can define the entries of the matrix $H$ as follows
\[
a=\lambda_3,\qquad
c=\lambda_1+\lambda_2-\lambda_3,
\qquad
b^2=\frac{(\lambda_3-\lambda_1)(\lambda_3-\lambda_2)}{2}.
\]
Either choice of sign for $b$ is admissible.
\end{corollary}

\begin{proof}
In both cases $b^2>0$, and substitution into
\[
\det(\lambda I-H)
=(\lambda-a)\bigl((\lambda-a)(\lambda-c)+2b^2\bigr)
\]
shows that the prescribed numbers are precisely the eigenvalues of
$H$. The conclusion follows from Proposition~\ref{prop:three-site-PST}.
\end{proof}

\begin{remark}
From the inverse spectral viewpoint, the preceding corollary
illustrates the role of indefiniteness in $PT$-symmetric
spin chains. For a Hermitian Jacobi matrix admitting perfect
state transfer, every consecutive spectral gap must be an
odd integer multiple of $\pi/T$. Thus the gap configuration
in the corollary can be realized only at the expense of
Hermiticity. Nevertheless, the corresponding $PT$-symmetric
Hamiltonian has a real spectrum and exhibits perfect
state transfer. Physically, this gap configuration allows
the energy levels to acquire the relative phases required
for perfect state transfer, even though their spacing is
incompatible with the Hermitian case.
\end{remark}

\subsection{Indefinite orthogonality and spectral signatures}

We next collect the orthogonal-polynomial facts needed
to extend the approach of Vinet and Zhedanov
\cite{VinetZhedanov} to our setting. The essential
difference from the classical case is that the
orthogonality functional is not positive definite,
which connects our framework with the theory of
indefinite orthogonality \cite{DerkachDerevyagin}.
Nevertheless, the functional is regular, so several
standard results can be drawn from \cite{Chihara}.
For the reader's convenience, we present the necessary
facts in a self-contained form. Readers interested
primarily in the main results may skip this section.

Let $H$ be a real tridiagonal matrix satisfying
\[
RHR=H,\qquad H^*G=GH,
\]
where
\[
G=\operatorname{diag}(\varepsilon_0,\ldots,\varepsilon_N),
\qquad \varepsilon_j\in\{1,-1\}.
\]
Since the signature is palindromic, we may replace $G$ by $-G$,
if necessary, and assume that
\[
\varepsilon_0=\varepsilon_N=1.
\]
Writing $a_j=H_{j,j}$ and $b_j=H_{j,j+1}$, the relation $H^*G=GH$
gives
\[
H_{j+1,j}=\varepsilon_j\varepsilon_{j+1}b_j,
\qquad a_j\in\mathbb R,
\quad b_j\in\mathbb R\setminus\{0\}.
\]

\begin{proposition}\label{prop:indefinite-orthogonality}
Suppose that $H$ has real, distinct eigenvalues
\[
x_0<x_1<\cdots<x_N.
\]
Let $P_n$ be the monic characteristic polynomial of the leading
principal submatrix of $H$ of order $n$, with $P_0=1$, and define
\[
\beta_0=1,\qquad
\beta_n=\prod_{j=0}^{n-1}b_j\quad (1\leq n\leq N),
\qquad
\chi_n(x)=\frac{P_n(x)}{\beta_n}\quad(0\leq n\leq N).
\]
Then the following statements hold.
\begin{enumerate}
\item The polynomials $P_n$ satisfy
\begin{equation}\label{eq:indefinite-recurrence}
P_{n+1}(x)=(x-a_n)P_n(x)
-\varepsilon_{n-1}\varepsilon_n b_{n-1}^2P_{n-1}(x),
\qquad 1\leq n\leq N,
\end{equation}
with $P_1(x)=x-a_0$.

\item There exist nonzero real weights $\omega_s$ such that
\begin{equation}\label{eq:general-indefinite-orth}
\sum_{s=0}^N\omega_s\chi_n(x_s)\chi_m(x_s)
=\varepsilon_n\delta_{nm},
\qquad 0\leq n,m\leq N.
\end{equation}
In particular, $\sum_{s=0}^N\omega_s=1$.

\item These weights satisfy the Christoffel formula
\begin{equation}\label{eq:general-christoffel}
\omega_s=\frac{\beta_N^2}
{P_N(x_s)P_{N+1}'(x_s)}.
\end{equation}

\item Let $q_s=\operatorname{sgn}(\omega_s)$, where
$\operatorname{sgn}(x)$ denotes the sign of a nonzero
real number $x$. Then
\begin{equation}\label{eq:general-signature-relation}
\chi_N(x_s)=\operatorname{sgn}(\beta_N)
(-1)^{N-s}q_s,
\qquad s=0,\ldots,N.
\end{equation}
\end{enumerate}
\end{proposition}

\begin{proof}
The recurrence \eqref{eq:indefinite-recurrence} follows by expanding
the determinant of a tridiagonal matrix along its last row. It also
shows that
\begin{equation}\label{eq:v-eigenvector}
\mathbf v_s=
\begin{pmatrix}
\chi_0(x_s)\\
\chi_1(x_s)\\
\vdots\\
\chi_N(x_s)
\end{pmatrix},
\qquad \chi_0=1,
\end{equation}
is an eigenvector corresponding to $x_s$. Indeed, the recurrence is
exactly the eigenvalue equation $H\mathbf v_s=x_s\mathbf v_s$,
with the final equation supplied by $P_{N+1}(x_s)=0$.

Since $H^*G=GH$, the usual argument for the
orthogonality of eigenvectors of Hermitian matrices
extends to the indefinite inner product. Thus,
eigenvectors $\mathbf v_s$ and $\mathbf v_t$
corresponding to distinct real eigenvalues
are $G$-orthogonal, that is,
\[
[\mathbf v_s,\mathbf v_t]_G
=\mathbf v_t^*G\mathbf v_s=0,
\qquad s\ne t.
\]
Next, put
\[
d_s=\mathbf v_s^T G\mathbf v_s.
\]
Since $H$ has $N+1$ distinct eigenvalues, the
corresponding eigenvectors $\mathbf v_s$ are
linearly independent and hence form a basis of
$\mathbb C^{N+1}$. If $d_s=0$, then $\mathbf v_s$
would be $G$-orthogonal to every vector in this
basis, and therefore to all of $\mathbb C^{N+1}$.
Since $G$ is nonsingular, this is impossible.
Thus $d_s\neq0$.

Now, if $V$ is the matrix with columns $\mathbf v_s$, then
\[
V^TGV=\operatorname{diag}(d_0,\ldots,d_N).
\]
Since $G^{-1}=G$, inversion gives
\[
V\operatorname{diag}(d_0^{-1},\ldots,d_N^{-1})V^T=G.
\]
Taking the $(n,m)$ entry and setting $\omega_s=d_s^{-1}$ yields
\eqref{eq:general-indefinite-orth}. In particular,
\[
\sum_s\omega_s=\varepsilon_0=1.
\]
As in the positive definite setting, we define
the linear functional
\[
\mathcal L[f]=\sum_{s=0}^N\omega_s f(x_s).
\]
By \eqref{eq:general-indefinite-orth}, the monic polynomials satisfy
\[
\mathcal L[P_nP_m]=h_n\delta_{nm},
\qquad h_n=\varepsilon_n\beta_n^2.
\]
In particular, $h_N=\beta_N^2>0$.

Next, for each $s$, consider the monic polynomial
\[
Q_s(x)=\frac{P_{N+1}(x)}{x-x_s}
\]
of degree $N$. Since $Q_s-P_N$ has degree at most $N-1$,
orthogonality gives
\[
\mathcal L[P_NQ_s]=\mathcal L[P_N^2]=h_N.
\]
On the other hand, $Q_s$ vanishes at every $x_j$ with $j\neq s$,
while $Q_s(x_s)=P_{N+1}'(x_s)$. Therefore,
\[
h_N=\omega_sP_N(x_s)P_{N+1}'(x_s),
\]
which proves \eqref{eq:general-christoffel}.

Finally,
\[
P_{N+1}(x)=\prod_{j=0}^N(x-x_j)
\]
implies
\[
\operatorname{sgn}P_{N+1}'(x_s)=(-1)^{N-s}.
\]
As $h_N>0$, formula \eqref{eq:general-christoffel} yields
\[
\operatorname{sgn}P_N(x_s)=q_s(-1)^{N-s}.
\]
Moreover, $H$ commutes with $R$ and has simple eigenvalues, so
$R\mathbf v_s=\sigma_s\mathbf v_s$ for some $\sigma_s\in\{1,-1\}$.
Comparing the first components, we find
\[
\sigma_s=\chi_N(x_s)\in\{1,-1\}.
\]
Since $P_N=\beta_N\chi_N$, this gives
\[
\chi_N(x_s)=\operatorname{sgn}(\beta_N)
q_s(-1)^{N-s},
\]
as claimed.
\end{proof}

\begin{remark}
The signs $q_s$ are the signatures of the corresponding
eigenvectors with respect to the $G$-inner product, since
\[
q_s=\operatorname{sgn}(\omega_s)
=\operatorname{sgn}(\mathbf v_s^T G\mathbf v_s).
\]
Moreover, by Sylvester's law of inertia, the numbers
of positive and negative $q_s$ coincide with the
numbers of positive and negative diagonal entries of $G$,
respectively.
\end{remark}

\subsection{Spectral characterization}

The preceding proposition allows us to extend the spectral spacing
criterion \cite{Kay10,VinetZhedanov} to the $PT$-symmetric settings. 

\begin{theorem}\label{thm:general-PST}
Let $H$ be a real tridiagonal matrix satisfying
\[
RHR=H,\qquad H^*G=GH,
\]
where $G$ is a diagonal signature matrix. Then PST, which is
\[
e^{-iTH}\mathbf e_0=e^{i\phi}\mathbf e_N,
\]
occurs at time $T>0$ if and only if $H$ has real, distinct eigenvalues
$x_0<\cdots<x_N$ satisfying
\begin{equation}\label{eq:general-PST-condition}
e^{-iT(x_{s+1}-x_s)}=-q_sq_{s+1},
\qquad s=0,\ldots,N-1,
\end{equation}
where
\[
q_s=(-1)^{N-s}\operatorname{sgn}P_N(x_s),
\]
with $P_N$ denoting the characteristic polynomial of the
leading $N\times N$ principal submatrix of $H$
(see Proposition~\ref{prop:indefinite-orthogonality}
for further details).
Equivalently,
\[
x_{s+1}-x_s=
\begin{cases}
(2m_s+1)\dfrac{\pi}{T}, & q_s=q_{s+1},\\[6pt]
2k_s\dfrac{\pi}{T}, & q_s=-q_{s+1},
\end{cases}
\]
where $m_s\geq0$ and $k_s\geq1$ are integers.
\end{theorem}

\begin{proof}
Suppose PST occurs at time $T$. By
Proposition~\ref{prop:reflection-PST}, the spectrum is real and
simple, and
\[
e^{-iTH}=e^{i\phi}R.
\]
Let $\mathbf v_s$ be the eigenvector of $H$ given by \eqref{eq:v-eigenvector}. Since $H$ and $R$ commute, we also have
$R\mathbf v_s=\chi_N(x_s)\mathbf v_s$. Thus, we obtain
\[
e^{-iTx_s}=e^{i\phi}\chi_N(x_s).
\]
Taking the ratio for consecutive eigenvalues and using
\eqref{eq:general-signature-relation}, we find
\[
e^{-iT(x_{s+1}-x_s)}
=\frac{\chi_N(x_{s+1})}{\chi_N(x_s)}
=-q_sq_{s+1}.
\]
Conversely, suppose the spectrum is real and simple and
\eqref{eq:general-PST-condition} holds. Again by
\eqref{eq:general-signature-relation}, we have that
\[
\frac{e^{-iTx_{s+1}}}{\chi_N(x_{s+1})}
=\frac{e^{-iTx_s}}{\chi_N(x_s)}
\]
for all $s$. Hence there is a $\phi\in\mathbb R$ such that
\[
e^{-iTx_s}=e^{i\phi}\chi_N(x_s),
\qquad s=0,\ldots,N.
\]
Since the eigenvectors $\mathbf v_s$ form a basis, this implies
\[
e^{-iTH}=e^{i\phi}R,
\]
and therefore $e^{-iTH}\mathbf e_0=e^{i\phi}\mathbf e_N$.
\end{proof}

\begin{remark}
When $G=I$, all signatures $q_s$ are positive, and
\eqref{eq:general-PST-condition} reduces to the classical
odd-gap condition. In the non-Hermitian case, the
signatures include both signs, so at least two
consecutive signatures must differ. Consequently,
every such $PT$-symmetric Hamiltonian exhibiting PST
has at least one consecutive spectral gap that is an
even integer multiple of $\pi/T$.
\end{remark}

\section{How to construct $PT$-symmetric spin chains with PST}

Although Theorem~\ref{thm:general-PST} provides
necessary and sufficient conditions for PST, it does not
guarantee the existence of a matrix with prescribed
spectral data satisfying these conditions. So far, we have
constructed such matrices explicitly only in the three-site case. We now
turn to the corresponding inverse spectral problem.

\subsection{Preliminaries}

It is well known that any set of $N+1$ distinct real numbers is the
spectrum of a unique mirror-symmetric Jacobi matrix of size $N+1$
with positive off-diagonal entries. Related inverse spectral
problems for generalized Jacobi matrices were studied in
\cite{DerkachDerevyagin,D06}. However, the class of generalized
Jacobi matrices is broader than the class of indefinite Jacobi
matrices considered here, and our matrices are also subject to
mirror symmetry. Thus, the results of
\cite{DerkachDerevyagin,D06} cannot be applied directly,
but the techniques developed there can be adapted to our setting.

The basic tool in \cite{DerkachDerevyagin,D06} is the
$m$-function of a generalized Jacobi matrix.
Recall that for a real tridiagonal matrix $H$ of
the form considered here, the $m$-function is given by
\[
m(z)=\mathbf e_0^T(zI-H)^{-1}\mathbf e_0
     =\frac{Q(z)}{P(z)},
\]
where $P(z)=\det(zI-H)$ and $Q(z)$ is the
characteristic polynomial of the principal submatrix
obtained by deleting the first row and column of $H$.
Both polynomials are monic, of degrees $N+1$ and $N$,
respectively. Using the Schur complement argument, we obtain
\begin{equation}\label{eq:inverse-fraction}
m(z)=
\cfrac{1}{z-a_0-
\cfrac{u_0}{z-a_1-
\cfrac{u_1}{\ddots-
\cfrac{u_{N-1}}{z-a_N}}}},
\qquad
u_j=\varepsilon_j\varepsilon_{j+1}b_j^2\ne0.
\end{equation}
Thus $m$ uniquely determines the diagonal coefficients $a_j$
and the products $u_j$ of the corresponding off-diagonal
entries. Once an off-diagonal sign convention is fixed,
it determines $H$.

We are now ready to prove the following uniqueness result.
The proof follows the approach used in
\cite{DerkachDerevyagin,D06}
(see also \cite{DMS21}).

\begin{proposition}\label{prop:uniqueness}
Let $x_0<\cdots<x_N$ be distinct real numbers.
Suppose that they are the eigenvalues of a real
tridiagonal matrix $H$ satisfying
\[
RHR=H,\qquad H^*G=GH,
\]
where $G$ is a diagonal signature matrix, and that
$H$ realizes PST for some $T>0$.
Then the eigenvalues uniquely determine the
$m$-function of $H$, which in turn uniquely
determines $G$ under the convention
$\varepsilon_0=1$, and determines $H$ up to
diagonal sign similarities.
\end{proposition}

\begin{proof}
Let
\[
P(z)=\prod_{s=0}^N(z-x_s)
\]
be the characteristic polynomial of $H$.

Since $H$ admits PST, it follows from
Theorem~\ref{thm:general-PST} that
\[
x_{s+1}-x_s=k_s\frac{\pi}{T},
\qquad k_s\in\mathbb N.
\]
The greatest common divisor of the integers $k_s$
must be odd, since otherwise all eigenvalues would
give rise to the same phase at time $T$, contradicting
PST. Dividing the integers $k_s$ by their greatest
common divisor therefore preserves their parities.
Since the resulting relatively prime integers are
uniquely determined by the spectral gaps, so are
the parities of the $k_s$.

By Proposition~\ref{prop:indefinite-orthogonality},
the eigenvectors $\mathbf v_s$ of $H$ can be
normalized so that their first components are $1$
and their last components are
$\sigma_s\in\{1,-1\}$. We also have
\[
\frac{\sigma_s}{\sigma_0}
=(-1)^{k_0+\cdots+k_{s-1}}
=:\eta_s,
\qquad s=0,\ldots,N,
\]
where $\eta_0=1$. In particular, the signs
$\eta_s$ are uniquely determined by the eigenvalues.

Let $Q$ be the characteristic polynomial of the
principal submatrix obtained by deleting the first
row and column of $H$. By mirror symmetry, $Q$
is also the characteristic polynomial of the
leading $N\times N$ principal submatrix.
Again, from Proposition~\ref{prop:indefinite-orthogonality}
and its proof, we see that
\[
Q(x_s)=\beta_N\sigma_s,
\qquad \beta_N=\prod_{j=0}^{N-1}b_j.
\]
Consequently,
\begin{equation}\label{eq:inverse-interpolation-values}
Q(x_s)=c\eta_s,\qquad s=0,\ldots,N,
\end{equation}
where $c=\beta_N\sigma_0\ne0$.
Then, by Lagrange interpolation,
\begin{equation}\label{eq:inverse-interpolation}
Q(z)=c\sum_{s=0}^N
\eta_s\frac{P(z)}{(z-x_s)P'(x_s)}.
\end{equation}
Since $Q$ is monic, comparing leading coefficients
yields
\begin{equation}\label{eq:inverse-S}
S:=\sum_{s=0}^N\frac{\eta_s}{P'(x_s)}
=\frac1c\ne0.
\end{equation}
Therefore,
\[
m(z)=\frac{Q(z)}{P(z)}
=\frac1S\sum_{s=0}^N
\frac{\eta_s}{(z-x_s)P'(x_s)},
\]
so the $m$-function is uniquely determined
by the eigenvalues.

Next, the $m$-function uniquely determines the
coefficients of the continued fraction
\eqref{eq:inverse-fraction}, and hence the diagonal
entries of $H$ and the products
\[
u_j=H_{j,j+1}H_{j+1,j}.
\]
Since $H^*G=GH$, we have
\[
u_j=\varepsilon_j\varepsilon_{j+1}b_j^2,
\]
and therefore
\[
\varepsilon_j\varepsilon_{j+1}
=\operatorname{sgn}(u_j),
\qquad
|b_j|=\sqrt{|u_j|}.
\]
Recalling our convention $\varepsilon_0=1$,
we recover $G$ uniquely. The remaining freedom
consists of the signs of the off-diagonal entries
of $H$, corresponding to diagonal sign similarities.
\end{proof}

\begin{remark}
It is worth mentioning that diagonal sign similarities
do not change the PST property, although they may change
the overall transfer phase. The same sign ambiguity occurs
in the Hermitian case and is usually removed by adopting
the convention $b_j>0$. In our case, mirror symmetry may
require different signs of the coefficients $b_j$, so we
do not adopt this convention.
\end{remark}

The preceding proposition establishes uniqueness, but does
not guarantee the existence of a matrix with prescribed
spectral data.

\begin{example}\label{example:broken-chain}
Consider the prescribed spectrum
\[
\{x_0,x_1,x_2,x_3\}=\{0,1,3,4\}.
\]
Its consecutive spectral gaps are $1,2,1$,
so the corresponding signs are
\[
(\eta_0,\eta_1,\eta_2,\eta_3)=(1,-1,-1,1).
\]
For
\[
P(z)=z(z-1)(z-3)(z-4),
\]
we have
\[
(P'(0),P'(1),P'(3),P'(4))
=(-12,6,-6,12).
\]
Therefore,
\[
S=-\frac1{12}-\frac16+\frac16+\frac1{12}=0,
\]
which contradicts the necessary condition
\eqref{eq:inverse-S}. Hence no matrix of the
required form can have this spectrum and
exhibit PST.
\end{example}

\subsection{A criterion for existence}

The preceding example shows that the spectral gap
condition alone does not guarantee existence.
The additional condition needed to resolve this issue
is regularity of the associated moment functional,
a standard notion in the theory of orthogonal
polynomials (see \cite{Chihara} for details).

Given distinct real numbers $x_0<\cdots<x_N$ and
a time $T>0$, define
\[
P(z)=\prod_{s=0}^N(z-x_s),\qquad
\eta_s=e^{-iT(x_s-x_0)}.
\]
Whenever $\eta_s\in\{1,-1\}$ for every $s$, put
\begin{equation}\label{eq:inverse-functional}
\mathcal F[f]=\sum_{s=0}^N
\frac{\eta_s}{P'(x_s)}f(x_s).
\end{equation}
Let
\[
\mu_k=\mathcal F[z^k],\qquad
\Delta_n=\det(\mu_{i+j})_{i,j=0}^{n-1},
\quad n=1,\ldots,N+1.
\]
The functional $\mathcal F$ is called regular
if $\Delta_n\ne0$ for $n=1,\ldots,N+1$.
Since the nodes are distinct and the weights in
\eqref{eq:inverse-functional} are nonzero,
$\Delta_{N+1}$ is automatically nonzero.

We can now give an existence criterion that
complements the preceding uniqueness result.

\begin{theorem}\label{thm:inverse-PST}
Let $x_0<\cdots<x_N$ be distinct real numbers
and let $T>0$. There exists a real tridiagonal
matrix $H$ with nonzero off-diagonal entries
and spectrum $\{x_0,\ldots,x_N\}$, satisfying
\[
RHR=H,\qquad H^*G=GH,
\]
where $G$ is a diagonal signature matrix,
and exhibiting PST at time $T$ if and only if
\begin{enumerate}
\item $\eta_s=e^{-iT(x_s-x_0)}\in\{1,-1\}$
for every $s$;
\item the functional \eqref{eq:inverse-functional}
is regular, that is,
\[
\Delta_n\ne0,\qquad n=1,\ldots,N.
\]
\end{enumerate}
When these conditions hold, the matrix is
determined up to diagonal sign similarities.
\end{theorem}

The coefficients can be recovered from the Hankel
determinants using standard formulas from the theory
of orthogonal polynomials
(see \cite[Chapter I, Sections 3--4]{Chihara}).
Setting $\Delta_0=1$, the products of the corresponding
off-diagonal entries of $H$ are given by
\begin{equation}\label{eq:offdiagonal-det}
u_j=\frac{\Delta_{j+2}\Delta_j}{\Delta_{j+1}^2},
\qquad j=0,\ldots,N-1.
\end{equation}
Similarly, the diagonal entries of $H$ are given by
\[
a_j=\frac{\widetilde\Delta_{j+1}}{\Delta_{j+1}}
-\frac{\widetilde\Delta_j}{\Delta_j},
\qquad j=0,\ldots,N,
\]
where $\widetilde\Delta_0=0$ and
$\widetilde\Delta_n$ is obtained from $\Delta_n$
by increasing the moment indices in the last
column by one, that is,
\[
\widetilde\Delta_n=
\begin{vmatrix}
\mu_0 & \cdots & \mu_{n-2} & \mu_n\\
\mu_1 & \cdots & \mu_{n-1} & \mu_{n+1}\\
\vdots & & \vdots & \vdots\\
\mu_{n-1} & \cdots & \mu_{2n-3} & \mu_{2n-1}
\end{vmatrix},
\qquad n=2,\ldots,N+1,
\]
with $\widetilde\Delta_1=\mu_1$.

\begin{proof}
Suppose first that such a matrix $H$ exists.
The first condition follows from the spectral
characterization of PST. By the proof of
Proposition~\ref{prop:uniqueness}, we have
$\Delta_1=S\ne0$. If $\Delta_k$ were the first
vanishing Hankel determinant, with $2\le k\le N+1$,
then \eqref{eq:offdiagonal-det} would give $u_{k-2}=0$,
contrary to the assumption that the off-diagonal
entries of $H$ are nonzero.

Conversely, suppose that both conditions hold.
Since $S=\Delta_1\ne0$, the functional
\[
\mathcal L[f]=\sum_{s=0}^N\omega_sf(x_s),
\qquad
\omega_s=\frac{\eta_s}{SP'(x_s)}
\]
is normalized by $\mathcal L[1]=1$ and is regular.
Consequently, there exist monic orthogonal
polynomials $P_0,\ldots,P_N$ satisfying
\begin{equation}\label{eq:inverse-OP-recurrence}
P_{j+1}(z)=(z-a_j)P_j(z)-u_{j-1}P_{j-1}(z),
\end{equation}
where $P_0=1$, $P_{-1}=0$, and all the
coefficients $u_j$ are nonzero.
The coefficients are real and uniquely
determined by $\mathcal L$. The terminal
polynomial is $P_{N+1}=P$.

Next, consider the monic polynomial obtained
by interpolation,
\[
Q(z)=\frac1S\sum_{s=0}^N
\eta_s\frac{P(z)}{(z-x_s)P'(x_s)}.
\]
Since $Q(x_s)=\eta_s/S$, we have
\[
\mathcal L[z^kQ(z)]
=\frac1{S^2}\sum_{s=0}^N\frac{x_s^k}{P'(x_s)}
=0,\qquad k=0,\ldots,N-1.
\]
Thus $Q=P_N$ and
\[
\prod_{j=0}^{N-1}u_j
=\mathcal L[P_N^2]=\frac1{S^2}>0.
\]
In particular,
\[
Q^2(z)-\prod_{j=0}^{N-1}u_j
\]
is divisible by $P(z)$.

By regularity, the rational function
$m(z)=Q(z)/P(z)$ has a continued fraction
representation of the form
\eqref{eq:inverse-fraction}, with the coefficients
$u_j$ given by \eqref{eq:offdiagonal-det}.
The algebraic part of the proof of
\cite[Theorem 4.2]{DMS21}
(see also \cite[Theorem 7.1]{DMS21})
then implies that this continued fraction
is palindromic, that is,
\[
a_j=a_{N-j},\qquad u_j=u_{N-1-j}.
\]

Since the product of the $u_j$ is positive,
the middle coefficient $u_{(N-1)/2}$ is positive
when $N$ is odd. Hence we can choose real
coefficients $b_j$ satisfying
\[
b_j^2=|u_j|,\qquad
b_{N-1-j}=\operatorname{sgn}(u_j)b_j.
\]
With $\varepsilon_0=1$ and
\[
\varepsilon_{j+1}
=\operatorname{sgn}(u_j)\varepsilon_j,
\]
the resulting matrix $H$ satisfies both
$RHR=H$ and $H^*G=GH$.

Finally, the spectral signatures of $H$ are
given by
\[
q_s=\operatorname{sgn}(\omega_s)
=(-1)^{N-s}\operatorname{sgn}(S)\eta_s.
\]
Thus the spectral gap condition of
Theorem~\ref{thm:general-PST} is satisfied,
and $H$ exhibits PST at time $T$.
By Proposition~\ref{prop:uniqueness}, $H$ is
unique up to diagonal sign similarities.
\end{proof}

Note that the reconstructed metric is
indefinite if and only if at least one consecutive
spectral gap is an even integer multiple of $\pi/T$.
Indeed, by the spectral signature relation,
an even gap reverses the sign of the corresponding
spectral weights, whereas an odd gap preserves it.

Example~\ref{example:broken-chain} shows why the spectral
phase condition alone is insufficient for existence.
Even when $\Delta_1\ne0$, higher Hankel determinants
may vanish, preventing the reconstruction of an
ordinary tridiagonal matrix.

\subsection{Krawtchouk polynomials and spectral surgery}

We now give a construction of spectra satisfying the
existence criterion of Theorem~\ref{thm:inverse-PST}.
The idea is based on the method of spectral surgery
developed by Vinet and Zhedanov \cite{VinetZhedanov},
which allows one to obtain new Jacobi matrices by
removing points from the spectrum of a given matrix.

We start with the Krawtchouk polynomials, which
correspond to one of the simplest Hermitian spin
chains admitting PST. The symmetric Krawtchouk
polynomials $K_n(x)=K_n(x;1/2,N)$ can be introduced
by means of the generating function
\[
(1-t)^x(1+t)^{N-x}
=\sum_{n=0}^N\binom{N}{n}K_n(x)t^n,
\qquad x=0,\ldots,N.
\]
They are orthogonal on $\{0,1,\ldots,N\}$
with respect to the positive weights
\[
w_s=2^{-N}\binom Ns,\qquad s=0,\ldots,N.
\]
The corresponding symmetric Jacobi matrix has
diagonal entries $N/2$ and off-diagonal entries
\[
b_j=\frac12\sqrt{(j+1)(N-j)},
\qquad j=0,\ldots,N-1.
\]
Its spectrum is $\{0,1,\ldots,N\}$, and it
exhibits PST at time $T=\pi$.

We apply spectral surgery, that is, we remove one
interior point $a\in\{1,\ldots,N-1\}$ from the spectrum. The new characteristic polynomial is
\[
\widetilde P(z)
=\frac{1}{z-a}\prod_{s=0}^N(z-s).
\]
The resulting spectrum has $N$ points, with
one consecutive gap equal to $2$ and all
remaining gaps equal to $1$. Thus it satisfies
the spectral phase condition at $T=\pi$.

To determine whether this spectrum corresponds
to a matrix of the required form, we consider
the functional \eqref{eq:inverse-functional}.
Since
\[
\widetilde P'(s)
=\frac{(-1)^{N-s}s!(N-s)!}{s-a},
\qquad s\ne a,
\]
and the corresponding phases are $(-1)^s$,
we obtain
\[
\begin{aligned}
\mathcal F_a[f]
&=\sum_{\substack{s=0\\s\ne a}}^N
\frac{(-1)^s}{\widetilde P'(s)}f(s)\\
&=\frac{(-1)^N}{N!}
\sum_{s=0}^N(s-a)\binom Ns f(s).
\end{aligned}
\]
Hence, up to a nonzero constant, $\mathcal F_a$
is obtained from the Krawtchouk functional
by multiplication by $x-a$. This is the
Christoffel transformation underlying spectral
surgery.

In contrast to the original positive functional,
$\mathcal F_a$ has weights of both signs and this case was not considered in \cite{VinetZhedanov}.
To apply Theorem~\ref{thm:inverse-PST}, we need
to establish its regularity. By the theory of
kernel polynomials
(see \cite[Chapter I, Theorem 7.1]{Chihara}),
the functional $\mathcal F_a$ is regular if and
only if
\[
K_n(a)\ne0,\qquad n=0,\ldots,N.
\]
Moreover, if $p_n$ denotes the monic Krawtchouk
polynomial of degree $n$, the corresponding
monic kernel polynomials are given by
\[
p_n^{(a)}(x)=
\frac{p_{n+1}(x)-r_np_n(x)}{x-a},
\qquad
r_n=\frac{p_{n+1}(a)}{p_n(a)}.
\]
Here we take
\[
p_{N+1}(x)=\prod_{s=0}^N(x-s),
\]
so that $r_N=0$ and $p_N^{(a)}=\widetilde P$.
The recurrence coefficients of the kernel
polynomials are given by
\begin{equation}\label{eq:kernel-diagonal}
a_j=\frac N2+r_{j+1}-r_j,
\qquad j=0,\ldots,N-1,
\end{equation}
and
\begin{equation}\label{eq:kernel-offdiagonal}
u_j=\frac{(j+1)(N-j)}4
\frac{r_{j+1}}{r_j},
\qquad j=0,\ldots,N-2.
\end{equation}
In terms of the normalization of the Krawtchouk
polynomials used above, we have
\[
r_j=-\frac{N-j}{2}
\frac{K_{j+1}(a)}{K_j(a)},
\qquad j=0,\ldots,N-1.
\]
Once the coefficients $u_j$ are known, the
off-diagonal entries and the signature matrix
of the reconstructed $N\times N$ matrix are
obtained from
\[
b_j^2=|u_j|,
\qquad
b_{N-2-j}=\operatorname{sgn}(u_j)b_j,
\]
and
\[
\varepsilon_{j+1}
=\operatorname{sgn}(u_j)\varepsilon_j,
\qquad \varepsilon_0=1.
\]
We now use the generating function to find
values of $a$ for which the regularity condition
holds and to obtain explicit formulas for the
corresponding coefficients.

\subsubsection{Existence for odd $N$}

Suppose that $N\ge3$ is odd and remove the
spectral point $a=1$. Substituting $x=1$
into the generating function gives
\[
(1-t)(1+t)^{N-1}
=\sum_{n=0}^N\binom Nn K_n(1)t^n.
\]
Comparing coefficients, we obtain
\[
\binom Nn K_n(1)
=\binom{N-1}{n}-\binom{N-1}{n-1},
\]
and therefore
\[
K_n(1)=\frac{N-2n}{N},
\qquad n=0,\ldots,N.
\]
Since $N$ is odd, none of these values
vanishes. Thus $\mathcal F_1$ is regular.

By Theorem~\ref{thm:inverse-PST}, the spectrum
\[
\{0,2,3,\ldots,N\}
\]
is realized by a real mirror-symmetric
tridiagonal matrix satisfying $H^*G=GH$
and exhibiting PST at time $\pi$.
Since the spectral weights have both signs,
the corresponding matrix $G$ is indefinite.

Furthermore, in this case we have
\[
r_j=-\frac{(N-j)(N-2j-2)}{2(N-2j)}.
\]
Substituting into \eqref{eq:kernel-diagonal}
and \eqref{eq:kernel-offdiagonal}, we obtain
\[
a_j=\frac{N+1}{2}
+\frac{N}{(N-2j)(N-2j-2)},
\qquad j=0,\ldots,N-1,
\]
and
\[
u_j=
\frac{(j+1)(N-j-1)(N-2j)(N-2j-4)}
{4(N-2j-2)^2},
\qquad j=0,\ldots,N-2.
\]
Thus the magnitudes of the off-diagonal entries
are given explicitly by
\[
|b_j|=
\frac12\sqrt{
\frac{(j+1)(N-j-1)
|(N-2j)(N-2j-4)|}
{(N-2j-2)^2}
}.
\]

In particular, for $N=3$ we recover the
three-point spectrum $\{0,2,3\}$ and the
coefficients of the three-site example
considered earlier.

\subsubsection{Existence for certain even $N$}

Suppose now that $N\ge6$ is even and remove
the spectral point $a=2$. The generating
function becomes
\[
(1-t)^2(1+t)^{N-2}
=\sum_{n=0}^N\binom Nn K_n(2)t^n.
\]
Comparing coefficients gives
\[
\binom Nn K_n(2)
=\binom{N-2}{n}
-2\binom{N-2}{n-1}
+\binom{N-2}{n-2},
\]
where binomial coefficients outside their
usual range are understood to be zero.
Simplifying, we obtain
\[
K_n(2)
=\frac{(N-2n)^2-N}{N(N-1)},
\qquad n=0,\ldots,N.
\]
Thus $K_n(2)=0$ precisely when
\[
(N-2n)^2=N.
\]
If $N$ is not a perfect square, this equation
has no integer solutions. Consequently,
$\mathcal F_2$ is regular.

It follows from Theorem~\ref{thm:inverse-PST}
that, for every even $N\ge6$ which is not
a perfect square, the spectrum
\[
\{0,1,3,4,\ldots,N\}
\]
is realized by a real mirror-symmetric
tridiagonal matrix with an indefinite
signature matrix $G$ and PST at time $\pi$.

To write the corresponding coefficients, put
\[
D_j=(N-2j)^2-N.
\]
Then
\[
r_j=-\frac{N-j}{2}\frac{D_{j+1}}{D_j},
\]
and formulas \eqref{eq:kernel-diagonal}
and \eqref{eq:kernel-offdiagonal} give
\[
a_j=\frac N2
+\frac{(N-j)D_{j+1}}{2D_j}
-\frac{(N-j-1)D_{j+2}}{2D_{j+1}},
\qquad j=0,\ldots,N-1,
\]
and
\[
u_j=\frac{(j+1)(N-j-1)}4
\frac{D_jD_{j+2}}{D_{j+1}^2},
\qquad j=0,\ldots,N-2.
\]
Consequently, the magnitudes of the
off-diagonal entries are
\[
|b_j|=\frac12\sqrt{
(j+1)(N-j-1)
\frac{|D_jD_{j+2}|}{D_{j+1}^2}
}.
\]

These examples illustrate how spectral surgery
can be used to construct non-Hermitian
$PT$-symmetric Hamiltonians with PST.
Removing a single interior spectral point
from a Hermitian PST spectrum introduces
an even gap and changes the positive
orthogonality functional into a signed one.
The question of existence then reduces to
the regularity of the modified functional.

Clearly, this construction is not restricted
to Krawtchouk polynomials. One can start with
other families of orthogonal polynomials
associated with Hermitian spin chains admitting
PST and apply the same procedure.

\subsection{Broken coupling configuration}

We conclude this section by returning to the spectrum
\[
\{0,1,3,4\},
\]
which cannot be realized by a tridiagonal matrix of
the required form exhibiting PST. We show that the
same spectrum admits a realization by a generalized
Jacobi matrix, although the underlying coupling
structure is different.

Recall that the corresponding functional is
\[
\mathcal F[f]=\sum_{s=0}^3
\frac{\eta_s}{P'(x_s)}f(x_s),
\]
where
\[
P(z)=z(z-1)(z-3)(z-4),\qquad
(\eta_0,\eta_1,\eta_2,\eta_3)=(1,-1,-1,1).
\]
Its first moments satisfy
\[
\mu_0=0,\qquad \mu_1=\frac23.
\]
In particular, the first Hankel determinant vanishes.
The remaining determinants satisfy
\[
\Delta_1=\Delta_3=0,\qquad
\Delta_2=-\frac49,\qquad
\Delta_4=1.
\]
Thus the functional is not regular, but its nonzero
Hankel determinants occur at degrees $2$ and $4$.
This leads naturally to a generalized Jacobi matrix
with two blocks of size $2$
(see \cite{DerkachDerevyagin} for further details).

To reconstruct such a matrix, we consider a continued
fraction expansion of the corresponding rational
function. As observed in \cite{DMS21}, the continued
fraction remains palindromic even when the functional
is not regular, due to the construction of the
rational function. Indeed, the interpolation condition
\eqref{eq:inverse-interpolation-values} gives
\[
Q(z)=z^2-4z+\frac32.
\]
We then obtain
\[
P(z)=Q(z)^2-\frac94
\]
and consequently,
\[
\frac{Q(z)}{P(z)}
=\cfrac{1}{Q(z)-\cfrac{9/4}{Q(z)}}.
\]
This is a palindromic $P$-fraction. Following \cite{DerkachDerevyagin}, consider the matrix
\[
J=
\begin{pmatrix}
0&-\frac32&0&\frac32\\
1&4&0&0\\
0&\frac32&0&-\frac32\\
0&0&1&4
\end{pmatrix}.
\]
It can be written in block form as
\[
J=\begin{pmatrix}A&B\\B&A\end{pmatrix},
\qquad
A=\begin{pmatrix}0&-\frac32\\1&4\end{pmatrix},
\quad
B=\begin{pmatrix}0&\frac32\\0&0\end{pmatrix}.
\]
In particular,
\[
\det(zI-J)=P(z),\qquad
\det(zI-A)=Q(z).
\]
The matrix $J$ is still selfadjoint with respect
to an indefinite inner product. Indeed, with
\[
W=\begin{pmatrix}0&1\\1&4\end{pmatrix},
\qquad
\mathcal G=\operatorname{diag}(W,W),
\]
we have
\[
J^T\mathcal G=\mathcal G J.
\]
Moreover, $J$ corresponds to the above $P$-fraction
in the sense that
\[
\mathbf e_0^T\mathcal G(zI-J)^{-1}\mathbf e_0
=\frac{Q(z)}{P(z)}.
\]

It is clear from the structure of $J$ that the
original spin-chain configuration is now broken.
Nevertheless, PST still occurs, although in a
different form. Consider the block reflection
\[
S=\begin{pmatrix}0&I_2\\I_2&0\end{pmatrix}.
\]
We have $SJS=J$. Moreover, a direct calculation
shows that at time $T=\pi$,
\[
e^{-i\pi J}=S.
\]
Thus, simultaneous and independent transfer occurs
at time $T=\pi$:
\[
e^{-i\pi J}\mathbf e_0=\mathbf e_2,
\qquad
e^{-i\pi J}\mathbf e_1=\mathbf e_3.
\]
In particular,
\[
e^{-i\pi J}(\mathbf e_0+\mathbf e_1)
=\mathbf e_2+\mathbf e_3.
\]

The coupling configuration of $J$ can be
represented schematically as follows:
\begin{center}
\begin{tikzpicture}[
>=stealth,
vertex/.style={circle,draw,minimum size=8mm}
]
\node[vertex] (v0) at (0,1.8) {$0$};
\node[vertex] (v1) at (3,1.8) {$1$};
\node[vertex] (v2) at (3,0) {$2$};
\node[vertex] (v3) at (0,0) {$3$};

\draw[<->,thick] (v0) -- (v1);
\draw[->,thick] (v1) -- (v2);
\draw[<->,thick] (v2) -- (v3);
\draw[->,thick] (v3) -- (v0);
\end{tikzpicture}
\end{center}
Here the arrows indicate the nonzero directed
couplings, while the transfer at time $\pi$
simultaneously exchanges the opposite vertices.

This example illustrates what happens when
regularity fails. The prescribed spectrum cannot
be realized by an ordinary tridiagonal matrix
of the class considered here, but it can still
be represented by a generalized Jacobi matrix
with nontrivial blocks. The resulting transfer
is associated with a different coupling
configuration rather than the original
nearest-neighbor spin chain.

\section{Conclusion}

We have studied perfect state transfer in a class of
$PT$-symmetric spin chains whose Hamiltonians in the
one-excitation sector are represented by indefinite
Jacobi matrices. We extended the spectral
characterization of PST to this setting and showed
how the parity of the consecutive spectral gaps is
related to the signatures of the corresponding
eigenvectors. In particular, by giving up Hermiticity,
one can realize gap configurations that are excluded
in the Hermitian case, while retaining a real spectrum
and perfect state transfer.

We also solved the corresponding inverse spectral
problem and gave explicit formulas for reconstructing
the Hamiltonian from the prescribed spectrum.
Combining the method of spectral surgery with the
theory of kernel polynomials, we constructed families
of non-Hermitian $PT$-symmetric spin chains with PST
and obtained explicit expressions for their coefficients.
The same approach can be applied to other families
of orthogonal polynomials associated with Hermitian
spin chains admitting PST.

Finally, an example involving a generalized Jacobi
matrix showed that even when a prescribed spectrum
does not admit the required tridiagonal realization,
perfect state transfer may still be possible in a
different coupling configuration.

\section*{Acknowledgments} The authors acknowledge the support of the NSF DMS grant 2349433. They are also indebted to Prof. Luke Rogers for many helpful and productive discussions. The first author would also like to thank Justin Dressel and Andrew N. Jordan for their interest in the problem and for encouraging him to pursue this line of research.

\section*{AI Use Disclosure}
ChatGPT (OpenAI) was used during the preparation of this
paper as an aid in exploring alternative derivations,
checking algebraic manipulations, identifying potentially
relevant literature, and improving the exposition.
All AI-assisted mathematical arguments and bibliographic
information appearing in the final manuscript were
independently verified by the first author, who takes
full responsibility for the correctness and content
of the paper.

\end{document}